\documentclass[twocolumn,showpacs,preprintnumbers,amsmath,amssymb]{revtex4}

\usepackage{graphicx,epsfig}
\usepackage{dcolumn}
\usepackage{bm}
\usepackage{setspace}

\usepackage{amsmath}

\begin{document}
\title{THERMODYNAMICS OF CHEMICAL POTENTIAL DEPENDENT POLYAKOV-NAMBU-JONA-LASINIO MODEL } 

\author{\bf Narayan Singh Yadav \footnote{email: narayansinghyadav1998@gmail.com} and S Somorendro Singh \footnote{email:sssingh@physics.du.ac.in}}
\affiliation{Department of Physics and Astro-Physics, University of Delhi, Delhi-110007, India}

\begin{abstract}
In an extended Nambu-Jona-Lasinio framework, in which quarks couple to 
a temporal gluon background encoded by the Polyakov loop, we investigate 
the connection between deconfinement and chiral symmetry restoration. 
We also examine how Polyakov-loop dynamics modify thermodynamic observables 
and shape the phase structure of strongly interacting matter at finite 
temperature and finite quark chemical potential. We calculate 
the thermodynamic behaviour of the two flavor $(N_f=2)$ and three color 
$(N_c=3)$ Polyakov loop extended Nambu-Jona-Lasinio (PNJL) model at finite 
temperature and finite quark chemical potential. The thermodynamic properties 
are obtained by solving the thermodynamic equation by using mean field 
approximation at finite temperature and chemical potential.  
The result shows the effect of the presence of the quark chemical potential 
in the phase transition and chiral symmetry restoration as the density 
increases the critical temperature shifted to lower values.  
This behaviour is shown by all the thermodynamic quantities calculated.  
\end{abstract}

\pacs{ 25.75.Ld, 12.38.Mh, 21.65.+f \\Keywords: Quantum Chromodynamics; Quark-Gluon Plasma; Polyakov Loop}
\maketitle
\section{\bf Introduction}
At long distances (equivalently, low energies), QCD must be treated 
nonperturbatively, typically via lattice field theory implemented with 
Monte Carlo sampling~\cite{JB,HJ,DP}. Lattice studies produce results 
both for the pure-gauge sector (for infinitely massive quarks) and 
for systems with dynamical quarks. These dynamical quarks have endured 
the sign issue of the fermions at finite quark chemical 
potential~$\mu_q$~\cite{KS}. Re-weighting, density-of-states methods 
and related techniques have been proposed to alleviate this difficulty~ 
\cite{CR,CRA,CRM,EL,ZF,ZFS,MD}.
An alternative strategy is to use effective models, most notably the MIT 
bag model~\cite{AC} and the Nambu-Jona-Lasinio (NJL) 
model~\cite{YN,MB,UV,SP}. The MIT bag framework serves the gluons and 
zero mass quarks as non-interacting degrees of 
freedom, implementing confinement phenomenologically via an added 
bag constant.
By contrast, the NJL model reproduces key low-energy aspects of QCD in 
particular chiral symmetry breaking through local four-fermion interactions, 
but it does not incorporate confinement since quark interactions are 
point-like and absence of gluon exchange.
\par
Improvements in computing resources have made lattice QCD studies of thermal 
systems at zero quark chemical potential $(\mu = 0)$ practicable. In contrast, 
calculations at finite chemical potential $(\mu > 0)$ are hampered by the 
infamous sign problem, and consequently the lattice results are still 
incomplete for details~\cite{PF,ZFSD}.
Various methods have been proposed to address the sign problem. 
A widely used approach uses the real chemical potential, because 
the fermionic determinant appearing in the Euclidean path integral is 
real in that case~\cite{PFO}. Physical quantities measured for the chemical 
potential $\mu$ such as the chiral condensate may be continued to real
$\mu$ until a singularity or phase boundary is reached. Moreover, by 
performing a Fourier transform of the grand-canonical partition function 
evaluated at chemical potential, one can, at least in principle, reconstruct 
the canonical partition function with a fixed quark number~\cite{AHD}.
\par
The standard NJL model captures the chiral symmetry of two-flavor QCD and 
its spontaneous breaking for $T<T_c$. In this approach, gluonic degrees of 
freedom are integrated out and replaced by a local four-fermion interaction 
among quark color currents. After a Fierz rearrangement, this interaction can 
be decomposed into mesonic and diquark channels, with the lightest 
color-singlet $q \bar{q}$  modes identified as the lowest-lying mesons. In 
particular, pions emerge naturally as Goldstone bosons below $T_c$. However, 
since the local $SU(N_c)$ gauge symmetry of QCD is reduced to a global 
$SU(N_c)$ symmetry in the NJL model, confinement is not retained. As a result, 
conventional NJL-type models are not well suited for describing $N_c=3$ 
thermodynamics near and above $T_c$, especially at finite quark chemical 
potential $\mu$.
\par
In the heavy-quark limit, the deconfinement transition is clearly stated, with 
the Polyakov loop acting as an order parameter. When dynamical quarks are 
included, however, the $Z(3)$ center symmetry of the $SU(3)$ gauge group is 
explicitly broken. In this case, no exact order parameter for deconfinement 
exists~\cite{AR}, although the Polyakov loop remains a useful indicator of the 
rapid crossover into the deconfined regime.
The Polyakov Nambu-Jona-Lasinio (PNJL) model preserves the relevant 
symmetries of $QCD$ and is therefore widely used as an effective theoretical 
framework for studying strongly interacting 
matter~\cite{IO,PV,BA,BAD,BAG,FK,MSM}. 
In the NJL model, the four-quark interaction is treated as a local contact 
term. In the standard PNJL framework, confinement effects are incorporated 
by coupling quarks to a static, homogeneous Polyakov-loop background through 
an effective potential, whose form is typically constrained by pure-gauge QCD. 
In the original PNJL formulation, both the parameter $T_0$ and the coupling 
$G$ are taken to be constants. Later, three extensions of the model were 
proposed. In the first, the coupling $G$ was made dependent on the Polyakov 
loop to incorporate gluonic effects, leading to the entangled PNJL (EPNJL) 
model. In the second, 
$T_c$ was permitted to have a dependency on the chemical potential, 
reducing to the pure-gauge value 
$T_c=270~MeV$ at $\mu=0$ and $N_f =0$; this version is referred to as 
the $\mu PNJL$ model~\cite{SGY}. In the third, $T_c$ was taken 
to depend on the 
magnetic-field strength in order to describe magnetic effects~\cite{FMC}. 
Nevertheless, the explicit Polyakov-loop dependence is often expected to 
produce only minor qualitative changes, since the dominant gluonic dynamics 
is already encoded in $G$, while the temporal background field associated 
with the Polyakov loop should not substantially modify it. Within this 
approximation, neglecting possible $\mu_q$ and $T$ dependence of 
$G$ is considered reasonable on the same footing as the other simplifying 
assumptions~\cite{FUK}.
\par
In this short article, the aim is to deeply explore the deconfinement 
transition of hot and dense matter using a Polyakov loop potential 
dependent on chemical potential instead of finite temperature. 
The Polyakov loop effective potential offers a valuable phenomenological 
framework for describing the $QCD$ phase structure at finite quark 
chemical potential~\cite{FKR,G,GR,GRR}.

 
\par 
We organize this paper as: In section~$\S$~$2$, we present the general
formalism of theoretical framework of the Lagrangian of two-flavour quarks  
and its grand canonical potential in the presence of the quark chemical 
potential in the Polyakov loop potential. In section~$\S$~$3$,
we represent the role of quarks in grand canonical potential of the two-flavor 
PNJL model. Again in section~$\S$~$4$, we represent the thermodynamic 
quantities of the PNJL model. In section~$\S$~$5$, we show the numerical
results and their discussions for the various thermodynamic quantities. 
However, the analysis with the effect of chemical potential on Polyakov loop
potential is mentioned in the section as a discussion.

\section{\bf GENERAL FORMALISM OF CHEMICAL POTENTIAL DEPENDENT PNJL MODEL} 
 The Lagrangian of the NJL model for two-flavour quarks is given 
as~\cite{Ratti}:

\begin{equation}
\mathcal{L}=\bar{\psi}\left( \iota \gamma^{\mu} \partial_{\mu}-m \right)\psi +\frac{G}{2}\left[\left( \bar{\psi}\psi \right)^2+\left(\bar{\psi}\iota\gamma_5 \tau\psi \right)^2 \right],
\end{equation}
where $m=5.5 ~MeV$, $G=2\times 5.496~GeV^{-2}$. 
Now we implement gluon dynamics in the NJL model by replacing the 
partial derivative $\partial_\mu$ term by $D^\mu$, known as co-variant 
derivatives. Here quark field interacts with vector field $A^{\mu}$. 
\begin{equation}
\mathcal{L}=\bar{\psi}\left( \iota \gamma_{\mu} D^{\mu}-m \right)\psi +\frac{G}{2}\left[\left( \bar{\psi}\psi \right)^2+\left(\bar{\psi}\iota\gamma_5 \tau\psi \right)^2 \right],
\end{equation}
where $\psi$ represents an isodoublet of flavor (u and d quarks) and $\tau$ 
are isospin Pauli matrices. $D^{\mu}=\partial^{\mu}-iA^{\mu}$ is co-variant 
derivative which is obtained by the interaction of quarks, where 
$A^\mu~=~\partial^\mu_0 A_0$, $A_0~=~gA^0_\alpha \frac{\lambda_\alpha}{2}$, 
temporal gauge field which represents the Polyakov loop $A_{4}=\delta A_{0},$
and $g$ is the gauge coupling and $\lambda_\alpha$ are the Gell-Mann matrices,  
and $\gamma_{5}$ is the dirac gamma matrices.
\par
The PNJL model firstly proposed by~Ref.\cite{YN}, improves the
generalization of the original NJL model, which has shortfalls
in describing the two main features of QCD as
deconfinement and chiral symmetry breaking, by adding the effect 
of confinement. The Lagrangian density is now redefined with correction 
of the Polyakov loop potential to give the detail structure of QCD 
phase diagram.
The Lagrangian density with the extended Polyakov loop potential is 
given as~\cite{anju,aj}: 
\begin{eqnarray}
\mathcal{L}&=&\bar{\psi}\left( \iota \gamma_{\mu} D^{\mu}-m \right)\psi +\frac{G}{2}\left[\left( \bar{\psi}\psi \right)^2+\left(\bar{\psi}\iota\gamma_5 \tau\psi \right)^2 \right] \nonumber \\
&-& U(\bar\phi,\phi,\mu, T)
\end{eqnarray}
where, $U(\bar\phi,\phi,\mu, T)$ is the Polyakov loop potential dependent
on chemical potential and finite temperature. Moreover, most of the 
time, the Polyakov loop potential is finite temperature dependent. 
However, in this article the chemical potential dependent Polyakov 
loop potential is taken for investigation.
After the use of the chemical potential there is a change in the Lagrangian
with this Polyakov loop potential. The potential describes the deconfinement
at finite temperature through the trace values of $\phi$ and its conjugate 
$\bar\phi$~\cite{Rossner,Dutra}.
Now the potential is defined in Ref.~\cite{va,dex,yuan}. 
\begin{eqnarray}
\mathcal{U}(\bar\phi,\phi,\mu, T)&=&\left( b_0T^4+b_1\mu^4 
+b_2T^2\mu^2\right)\bar\phi\phi \nonumber \\ 
&+&b_3 T_c^4  \ln \{ 1-6\bar\phi\phi+4(\bar\phi^{3}+\phi^3) \nonumber \\
&-&3(\bar\phi\phi)^2 \}
\end{eqnarray}
where $T_c=160~MeV $ is frequently taken as the critical temperature for 
the deconfinement phase transition in the PNJL model~\cite{adumitru,cratti2}.
The Polyakov loop effective potential governs the dynamics of $\phi$ and it 
is constructed such that its minimum is defined at $\phi=0$, in the confined 
phase. For temperature above the critical value, the system undergoes 
spontaneous symmetry breaking and the minimum shifts to a non-zero 
finite value of $\phi\neq 0$. 
In the asymptotic high temperature limit $T\rightarrow \infty$, the Polyakov 
loop approaches $\phi \to 1$~\cite{yaoki}. Moreover logarithmic singularity 
of the potential as $\bar\phi,~\phi \to 1~$ensures that $\phi$ remains bounded 
by unity, reaching this limit only asymptotically as $T \to \infty$. 
The parameters of the potential are then fixed by fitting to pure gauge $QCD$ 
thermodynamics~\cite{Roessner}.  
The constants $b_{0},~b_{1},~b_{2}$ and 
$b_{3}$ have the same value as used in many literature~\cite{san,wang}.
So the constants are given as:
\begin{equation}
b_{0}=~-1.85,~b_{1}=-1.44 \times 10^{-3},\\
~~b_{2}=-0.08,~~b_3=-0.4.
\end{equation}
However, if we consider the temperature as zero, then the Polyakov loop
potential is completely changed to chemical potential dependent one.
\begin{eqnarray}
\mathcal{U}_{0}(\bar\phi,\phi,\mu)&=&b_1\mu^4(\bar\phi\phi) 
+b_3 T_0^4  \ln \{ 1-6\bar\phi\phi \nonumber \\
&+&4(\bar\phi^{3}+\phi^3)-3(\bar\phi\phi)^2 \}
\end{eqnarray}
The $\mathcal{U}_{0}$ is known as the effective potential. This effective 
potential $\mathcal{U}_{0}$ is built to model the confinement and 
deconfinement transition. The Polyakov loop variable function
$\phi$ is defined through the trace of the Polyakov loop matrix  
$L(\vec{x})$ and its conjugate pair.
\begin{equation}
\Phi[A]=\frac{1}{N_c}Tr_cL{\vec{x}},\ \ \ \ \Phi^*[A]=\frac{1}{N_c}Tr_cL^{\dag}{\vec{x}}
\end{equation}
where $L$ is a mapping representation in color space related to the 
gauge field and it is defined as:
\begin{equation}
L(\vec{x})=\mathcal{P}~exp\left[\iota\int_{0}^{\beta}d\tau A_4(\vec{x},\tau) \right].
\end{equation}
Here $\mathcal{P}$ denotes path ordering in Euclidean time,
 $\beta=1/T$ is the inverse temperature, and  $A_4=\iota A_0$. 
At zero quark chemical potential, we have $\phi=\bar\phi$ and 
the Polyakov loop is the order parameter for deconfinement phase 
transition.
\par
In the heavy-quark limit, QCD exhibits a $Z_3$ center symmetry, which is 
spontaneously broken in the high temperature phase. The thermal expectation 
value of the traced Polyakov loop, $\langle\phi\rangle$, serves as the order 
parameter for this symmetry: $\langle\phi\rangle \cong 0$ in the confined 
phase at low temperature, whereas $\langle\phi\rangle \neq 0$ this is used 
in high temperature state of the deconfined matter. For the $SU(3)_c$ gauge 
group, the Polyakov-loop 
matrix $L$ is unitary and uni-modular, satisfying $LL^{\dag}=1$ and $det~L=1$, 
and it can be chosen in diagonal form as
\begin{equation}
L = diag(e^{\iota\phi}, e^{\iota\bar\phi}, e^{-\iota(\phi + \bar\phi)}).
\end{equation}
With the constraint $\iota\phi~+~\iota\bar\phi~+~(-\iota(\phi + \bar\phi)) ~=~0$ imposed by $det~L~=~1$.

\section{\bf Quarks in the PNJL Model}
The grand canonical potential for $PNJL ~(N_f = 2)$ model in the 
mean-field approximation is given by the following equation: 
\begin{equation}
\Omega(\phi, \bar\phi, m, T, \mu) = \mathcal{U}(\phi, \bar\phi, \mu, T) + G<\bar q q>^2 + \Omega_q,
\end{equation}
where the quark term is given as: 
\begin{equation}
\begin{split}
\Omega_q = & -2N_c N_f\int \frac{d^3 p}{(2\pi)^3} \left[ E_p - E_p(M_p = m_0) \right] \\& -2N_f T\int \frac{d^3 p}{(2\pi)^3}\left[\ln Z^+_{\phi}(E_p) + \ln Z^-_{\phi}(E_p)\right].
\end{split}
\end{equation}
Here the functions are as:
\begin{equation}
Z^+_{\phi}(E_p)= [1 + 3(\phi + \bar\phi e^{-(E_p-\mu)/T})e^{-(E_p-\mu)/T} + e^{-3(E_p-\mu)/T} ]
\end{equation}
\vspace{0.5cm}
\begin{equation}
Z^-_{\phi}(E_p)= [1 + 3(\bar\phi + \phi e^{-(E_p+\mu)/T})e^{-(E_p+\mu)/T} + e^{-3(E_p+\mu)/T} ]
\end{equation}
where $E_p = \sqrt{p^2 + m^2}$ is the quasi-particle energy of the quarks. 
Here, $E_p - \mu$ represents the fermion and $E_p + \mu$ represents the 
antifermion~\cite{PCM,JFS}. We take two flavor $N_f = 2$ and 
three degree of color $N_c = 3$.
\par
It was shown in the~Ref.\cite{HHW} that calculation of the NJL model can also 
be used for the representation of the extended NJL (PNJL) model by 
initializing a simplified fermi-dirac 
distribution function for the particle as well as for the antiparticle as:
\begin{equation}
f^+_\phi(E_p) = \frac{\bar\phi e^{-(E_p-\mu)/T} + 2\phi e^{-2(E_p-\mu)/T} + \phi e^{-3(E_p-\mu)/T}}{Z^+_\phi (E_p)}
\end{equation}
and
\begin{equation}
f^-_\phi(E_p) = \frac{\phi e^{-(E_p+\mu)/T} + 2\bar\phi e^{-2(E_p+\mu)/T} + \phi e^{-3(E_p+\mu)/T}}{Z^-_\phi (E_p)}.
\end{equation}
However, under charge conjugation, the roles of quarks and anti-quarks are 
interchanged. 
In the PNJL model, this symmetry also exchanges the Polyakov loop $\phi$ and 
its conjugate $\bar\phi$. Consequently, the fermi dirac distribution 
satisfies $f^+(E_p,\mu) = f^-(E_p,-\mu)$.
\par
Although the Polyakov loop is generally complex, the thermodynamic potential 
remains real because of color-space symmetry. A noteworthy feature of the PNJL 
thermodynamic potential is its low-temperature behavior. In the limit 
$\phi,~ \bar\phi \to 0$, which is expected at low temperature, the one- and 
two-quark contributions are strongly repressed, and only the three-quark 
term of the form $e^{-3(E\pm \mu)/T}$ survives. In this way, the PNJL model 
effectively imitates quark confinement through color-singlet three-quark states.The resulting repression of quark degrees of freedom at low temperature 
provides a qualitative description of QCD thermodynamics that is superior 
to the standard NJL model, in which constituent quarks remain plentiful even 
in the confined regime. However, within the mean-field approximation, the 
model includes only the three-quark sector and does not generate explicit 
one- and two-quark states, which are also relevant at low temperatures.
\par
To obtain the main field result, we need to find the minima of thermodynamic 
potential density. Minimizing the thermodynamic potential 
with respect to $m$, $\phi$, and $\bar\phi$ determines the dynamical 
quark mass $m$, the Polyakov loop 
$\phi$, and its conjugate $\bar\phi$ as:
\begin{equation}
\frac{\partial \Omega}{\partial \Phi}=0,~~  \frac{\partial \Omega}{\partial \bar{\Phi}}=0 ~~~ and ~~~\frac{\partial\Omega}{\partial m}=0,
\end{equation}
with the expression below:
\begin{equation}
\begin{split}
\frac{\partial \Omega}{\partial \Phi}=0
&= (b_0 T^{4} + b_1\mu^4 + b_2T^2\mu^2)\bar{\phi} \\
&+ b_3T_c^4 \left[
\frac{-6\bar{\phi}+12\phi^2-6\phi\bar{\phi}^2}
{1-6\phi\bar{\phi}+4(\bar{\phi}^3+\phi^3)-3(\bar{\phi}\phi)^2}
\right] \\
&-12T \int_{\Lambda}\frac{d^{3}p}{(2\pi)^{3}}
\left[
\frac{e^{-2(E_p-\mu)/T}}{D_{-}(p)}
+\frac{e^{-(E_p+\mu)/T}}{D_{+}(p)}
\right]
\end{split}
\end{equation}
and 
\begin{equation}
\begin{split}
\frac{\partial \Omega}{\partial \bar{\Phi}}=0
&=(b_0 T^{4}+ b_1\mu^4 + b_2T^2\mu^2)\phi \\
&+b_3T_c^4 \left[
\frac{-6\phi+12\bar{\phi}^2-6\bar{\phi}\phi^2}
{1-6\phi\bar{\phi}+4(\bar{\phi}^3+\phi^3)-3(\bar{\phi}\phi)^2}
\right] \\
&-12T \int_{\Lambda}\frac{d^{3}p}{(2\pi)^{3}}
\left[
\frac{e^{-2(E_p-\mu)/T}}{D_{-}(p)}
+\frac{e^{-(E_p+\mu)/T}}{D_{+}(p)}
\right],
\end{split}
\end{equation}
where $D_-(p)$ and $D_+(p)$ are as:
\begin{equation}
\begin{split}
 &D_-(p) \\& ={1+3\left(\bar{\Phi}+\Phi e^{-(E_{p}-\mu)/T}\right)e^{-(E_{p}-\mu)/T} 
+e^{-3(E_{p}-\mu)/T}}
\end{split}
\end{equation}
and 
\begin{equation}
\begin{split}
& D_+(p) =\\&  {1+3\left({\Phi}+\bar\Phi e^{-(E_{p}+\mu)/T}\right)e^{-(E_{p}+\mu)/T}
+e^{-3(E_{p}+\mu)/T}}.
\end{split}
\end{equation}
The gap equation for the mass will be as:
\begin{equation}
\frac{\partial\Omega}{\partial m}=0,
\end{equation}
where 
\begin{equation}
\begin{split}
m=m_0+2G N_c N_{f} \!\int_{\Lambda}\!\frac{d^{3}p}{(2\pi)^{3}}\frac{2m}{E_p}
\Bigg[
1-f^+_\phi(E_p)-f^-_\phi(E_p)
\Bigg].
\end{split}
\end{equation}
Under charge conjugation, $\phi$ and $\bar\phi$ are interchanged, and this 
symmetry is demonstrated in the relation between the gap equations in Eqn. (15) 
and (17). In particular, it implies that the two equations are mapped into 
one another under $\mu \to -\mu$, and hence they coincide at $\mu=0$. Moreover, for $\phi=\bar\phi=1$, Eqn. (20) reduces to the standard NJL gap equation, 
corresponding to the limit in which the quarks are no longer coupled to 
the $SU_c(2)$ background (gauge) field.

\section{\bf Thermodynamic Quantities Of PNJL Model at Finite Quark Chemical Potential}
\par
A primary goal of the work is to calculate thermodynamic properties with 
the help of the PNJL model and to show the similarities with lattice data available for full 
QCD thermodynamics at finite chemical potential.
\par
The thermodynamics of a system is described within the grand-canonical ensemble, which is defined in terms of the Hamiltonian 
$H$ as follows:
\begin{equation}
e^{-(V\Omega)/T}= Tr e^{-(H-\mu N)/T},
\end{equation}
where $N$ is particle number operator, $\mu$ is quark chemical 
potential. If $\Omega $ is known, then we can calculate the basic 
thermodynamic quantities like the pressure $p$, the energy density 
$\varepsilon$, interaction measurement $(\varepsilon-p)$, entropy density $s$, 
quark number density $n_q$, specific heat $C_v$ and susceptibility $\chi_q$.
The pressure in terms of the standard thermodynamic relation is given 
as function of temperature $T$ and chemical potential $\mu$ as:
\begin{equation}
p(T, \mu, m)= -\Omega(T,\mu, m).
\end{equation}
To get the physical pressure we need to re-normalize the thermodynamic 
potential by the difference of pressure at finite chemical potential and pressure at zero chemical potential, this leads to 
\begin{equation}
\frac{p}{T^4}=\frac{p(T, \mu, m) - p(0, 0, m)}{T^4},
\end{equation} 
\par
As the temperature and the chemical potential are increased, the pressure 
must approach the Stefan Boltzmann limit, which is given as: 
\begin{equation}
\begin{split}
\frac{p_{SB}}{T^4} =& (N^2_c - 1) \frac{\pi^2}{45} \\& + N_c N_f\bigg[ \frac{7\pi^2}{180} + \frac{1}{6} \bigg(\frac{\mu}{T}\bigg)^2 + \frac{1}{12\pi^2} \bigg(\frac{\mu}{T}\bigg)^4\bigg] \simeq 4.053,
\end{split}
\end{equation}
where first term represents gluons contribution and second term 
corresponds to quarks contribution.
\par
The entropy density is also examined to characterize the equilibrium and 
disordered phases of the system. Since entropy is obtained from the first 
derivatives of the thermodynamic potential, the entropy density as a 
function of temperature and chemical potential is given by:
\begin{equation}
s(T, \mu)=-\frac{\partial\Omega(T, \mu)}{\partial T}.
\end{equation} 
Then after, the energy density relation can be used as:
\begin{equation}
\epsilon(T, \mu) = -p(T, \mu) + T s(T, \mu).
\end{equation}
\par
The effect of the Polyakov loop is investigated on the thermodynamic 
properties by examining conserved quark-number observable, such as the 
quark number density $n_q(T, \mu)$ and the corresponding 
susceptibility $\chi_q(T, \mu)$. 
Both quantities are found from derivatives of the thermodynamic potential 
with respect to the quark chemical potential. 
Moreover, particle fluctuations arise when the system is driven away 
from chemical equilibrium. In such cases, the fluctuations originate 
from an imbalance 
between particles and antiparticles. Accordingly, the number density can 
be related to the thermodynamic potential through its variation with 
respect to the chemical potential. The quark number density is given by 
\begin{equation}
n_q(T,\mu) = -\frac{\partial \Omega(T, \mu)}{\partial \mu}.
\end{equation}
\par 
The quark number susceptibility $\chi_q(T, \mu)$, quantifies how the quark number density $n_q(T, \mu)$ responds to variations in the quark chemical potential. It is of particular 
interest in the study of the tricritical point, since quark susceptibility 
$\chi_q(T, \mu)$ is 
expected to diverge there. This divergence reflects the critical growth of 
fluctuations of the scalar-isoscalar $\sigma$  field~\cite{YHT,HF,MAS}. 
The net-quark number susceptibility is defined as
\begin{equation}
\chi_q = \frac{\partial n_q(T, \mu)}{\partial \mu}
= -\frac{\partial^2 \Omega(T, \mu)}{\partial \mu^2}.
\end{equation}
\par
At last, the specific heat, $C_V$ at constant volume is evaluated and it is a 
useful thermodynamic probe of the response of the system to temperature 
variations. It is 
particularly sensitive to the vicinity of the chiral crossover or critical 
region. In the 
PNJL framework, it is obtained from the equilibrium grand potential 
\(\Omega_{\rm q}\), evaluated at the mean-field solution of the gap 
equations for the chiral and the Polyakov loop variables,
and therefore the specific heat at constant volume can be written as
\begin{equation}
C_V = \left(\frac{\partial \epsilon}{\partial T}\right)_V
     = -T\left(\frac{\partial^2 \Omega_{\rm q}}{\partial T^2}\right)_V.
\end{equation}
\par
\begin{figure}[h!]
\resizebox*{3.5in}{3.5in}{\rotatebox{360}{\includegraphics{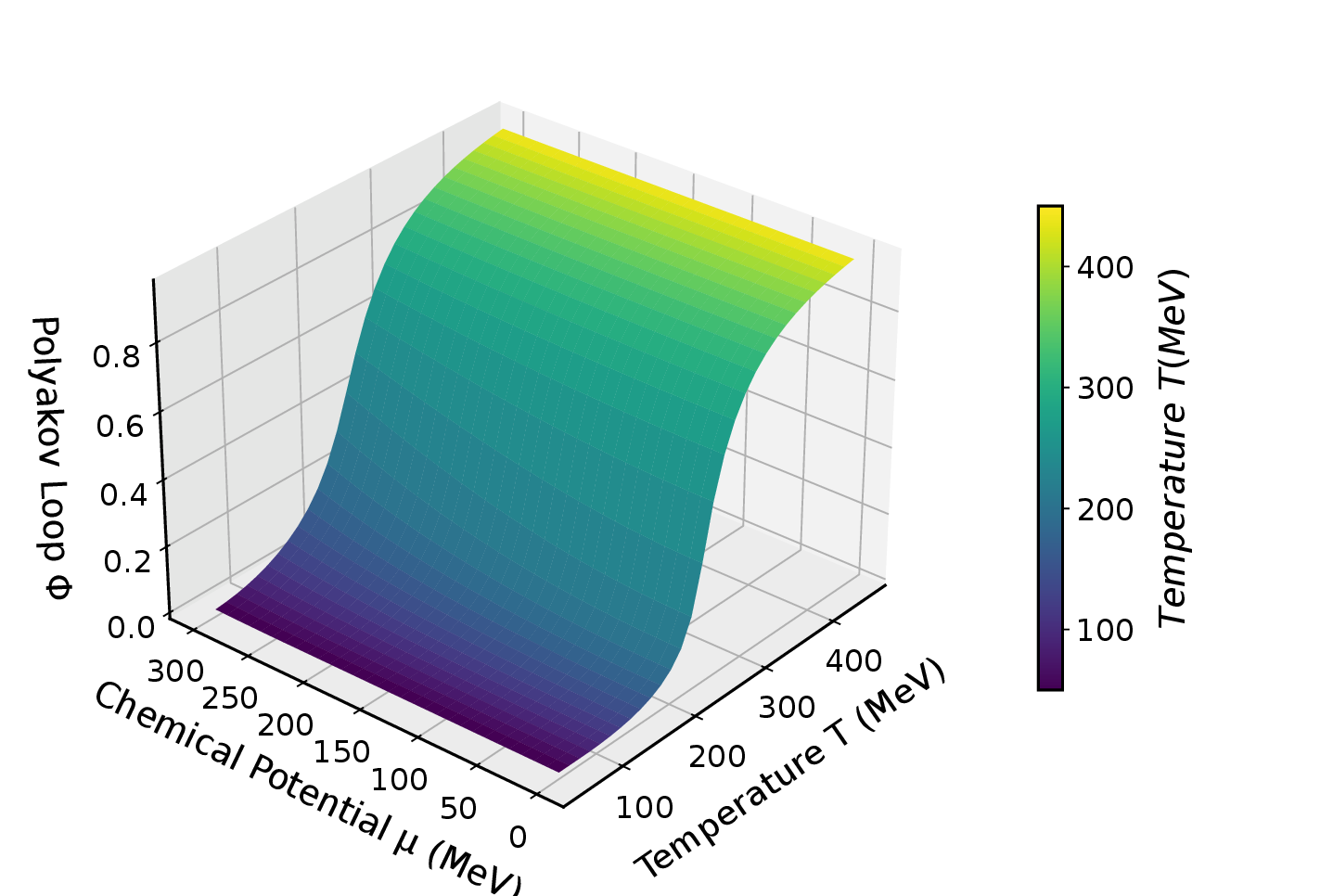}}}
\vspace*{0.5cm}
\caption[]{
Polyakov loop 3D vs temperature $T~(MeV)$ and quark chemical potential $\mu$~(MeV).      
}
\label{scaling}
\end{figure}
\par
\begin{figure}[t]
\centering
\includegraphics[width=3.1in]{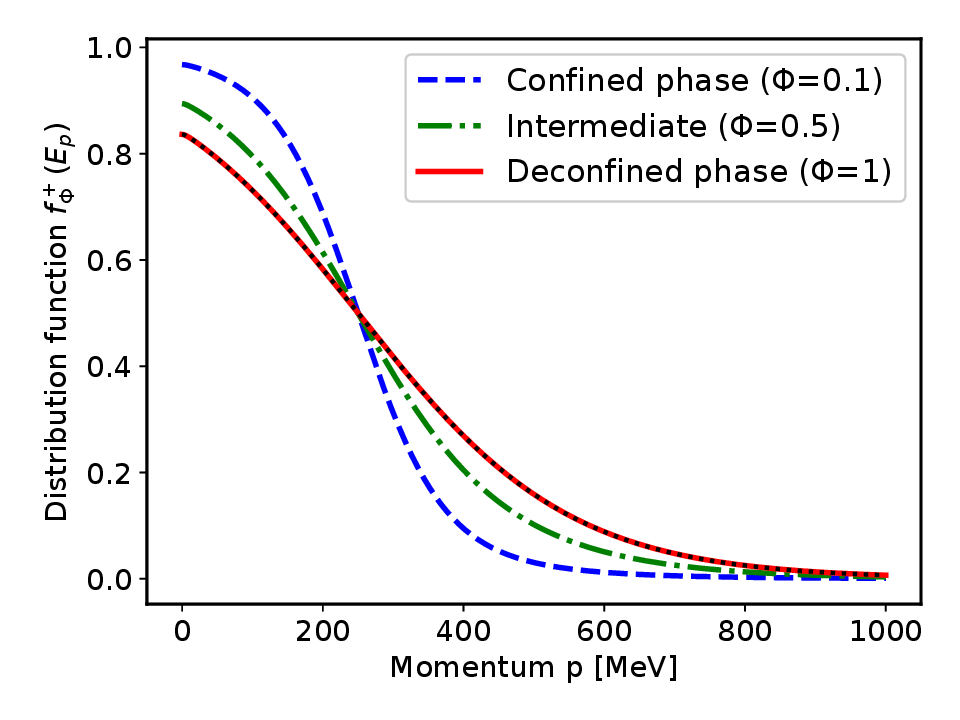}
\caption{Fermi quark distribution function $f^+_\phi(E_p)$ vs momentum $p~(MeV)$ for the various values of the Polyakov loop $\phi$, from confined to deconfined phase.}
\label{scaling}
\end{figure}
\par
\begin{figure}[t]
\centering
\includegraphics[width=3.1in]{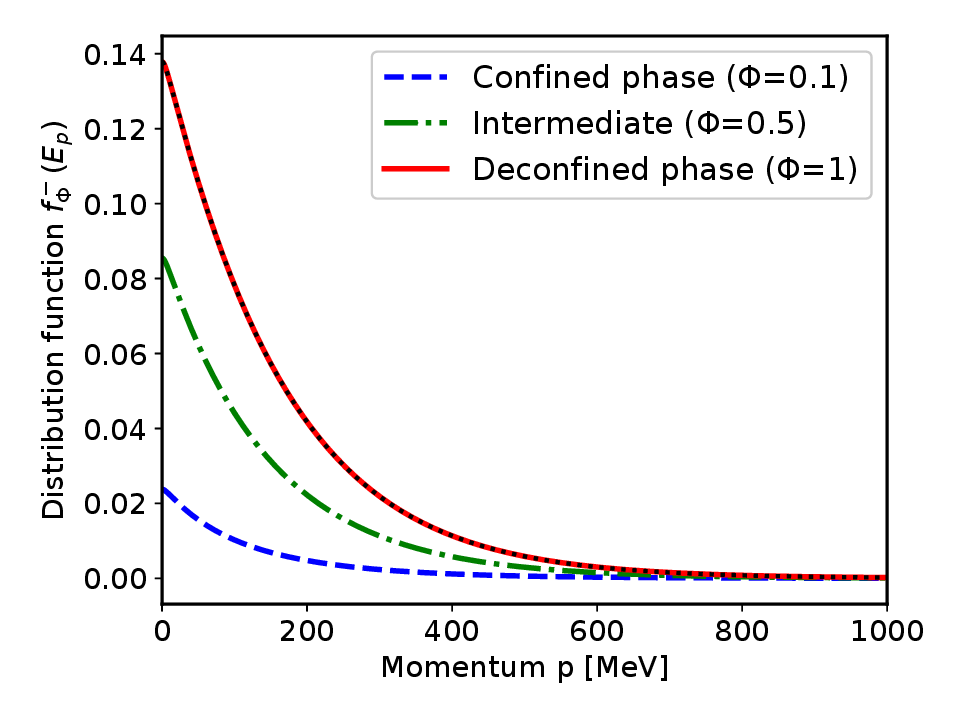}
\caption{Fermi anti quark distribution function $f^-_\phi(E_p)$ vs momentum 
$p~(MeV)$ for the various values of the Polyakov loop $\phi$, from confined 
to deconfined phase.}
\label{scaling}
\end{figure}
\par
\begin{figure}[t]
\centering
\includegraphics[width=3.1in]{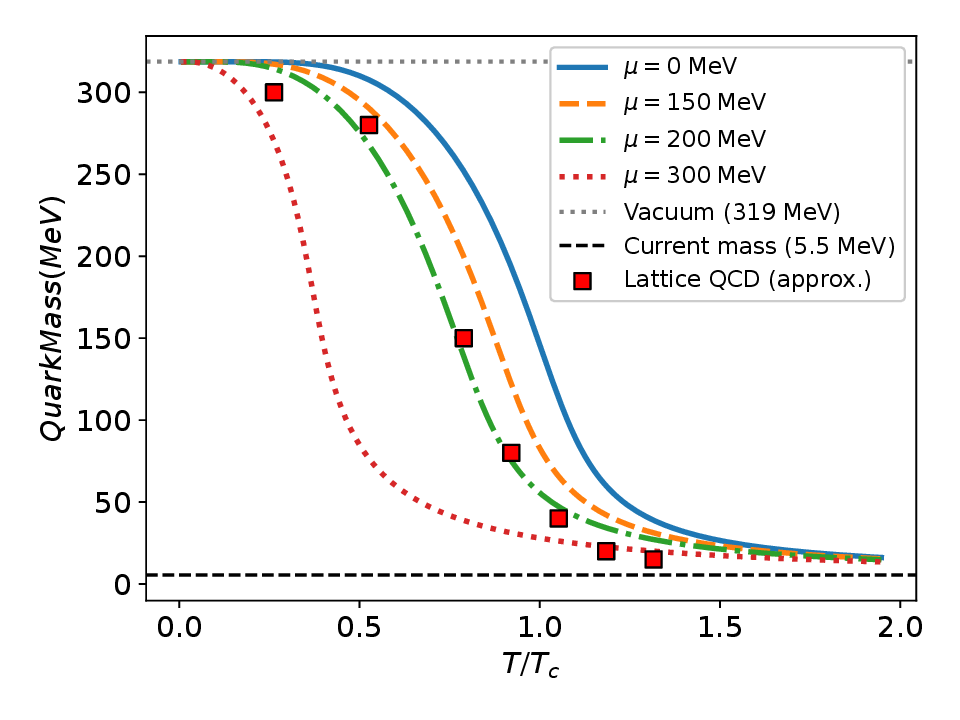}
\caption[]{
Quark mass vs scaled temperature $T/T_c$ for the various values of the quark 
chemical potential $\mu$.      
}
\label{scaling}
\end{figure}

\par
\begin{figure}[t]
\centering
\includegraphics[width=3.1in]{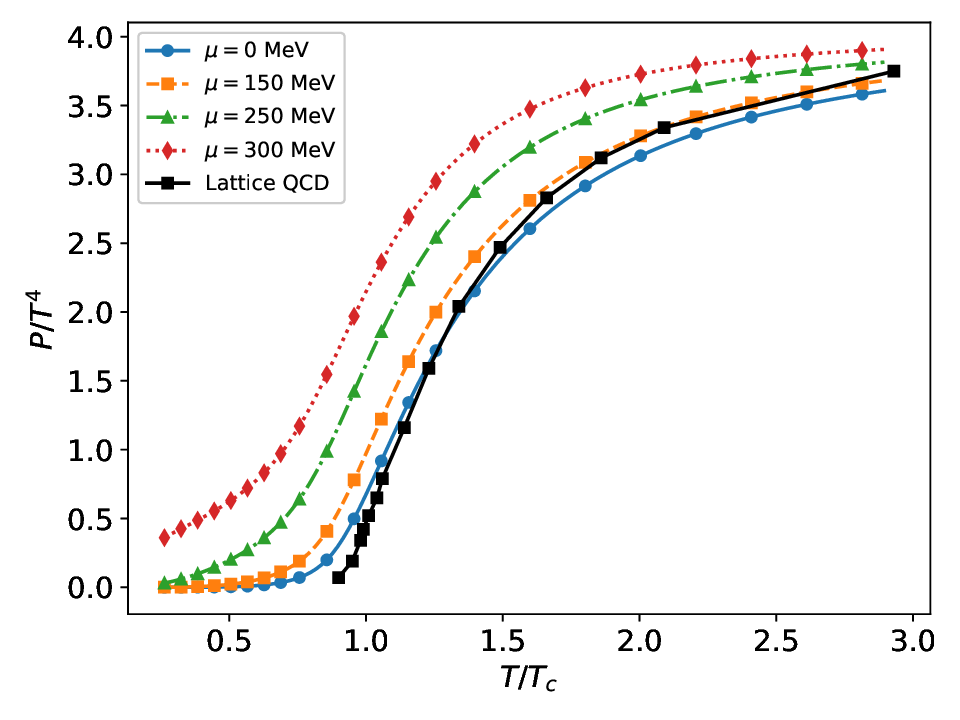}
\caption[]{
Pressure vs scaled temperature $T/T_c$ for the various values of the quark 
chemical potential $\mu$.      
}
\label{scaling}
\end{figure}
\par
\begin{figure}[t]
\centering
\includegraphics[width=3.1in]{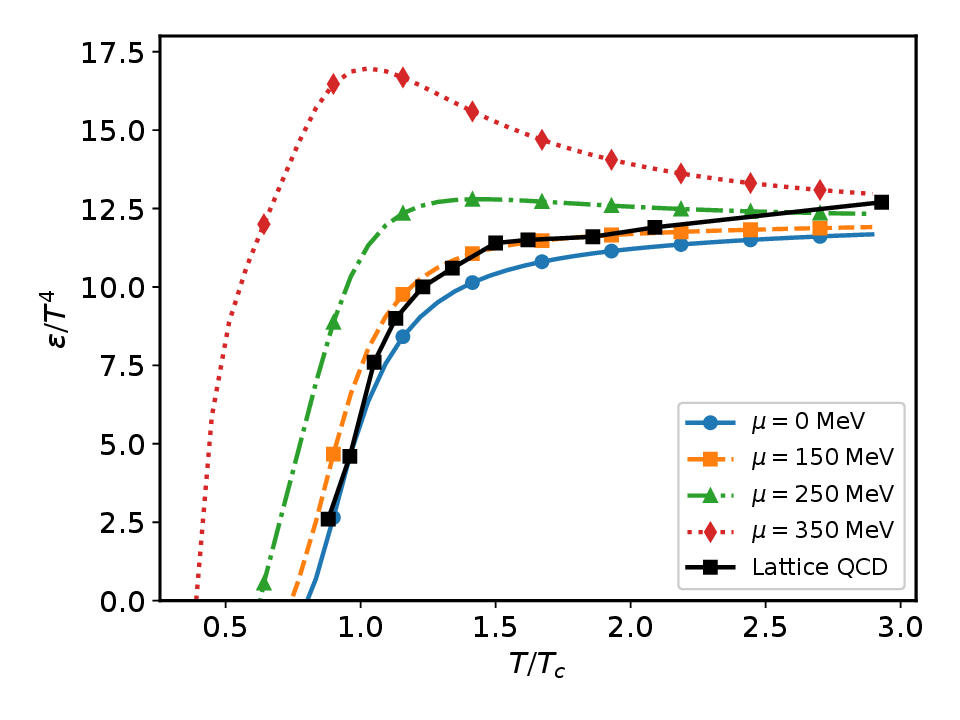}
\caption[]{
Energy density vs scaled temperature $T/T_c$ for the various values of the 
quark chemical potential $\mu$.      
}
\label{scaling}
\end{figure}

\par
\begin{figure}[t]
\centering
\includegraphics[width=3.1in]{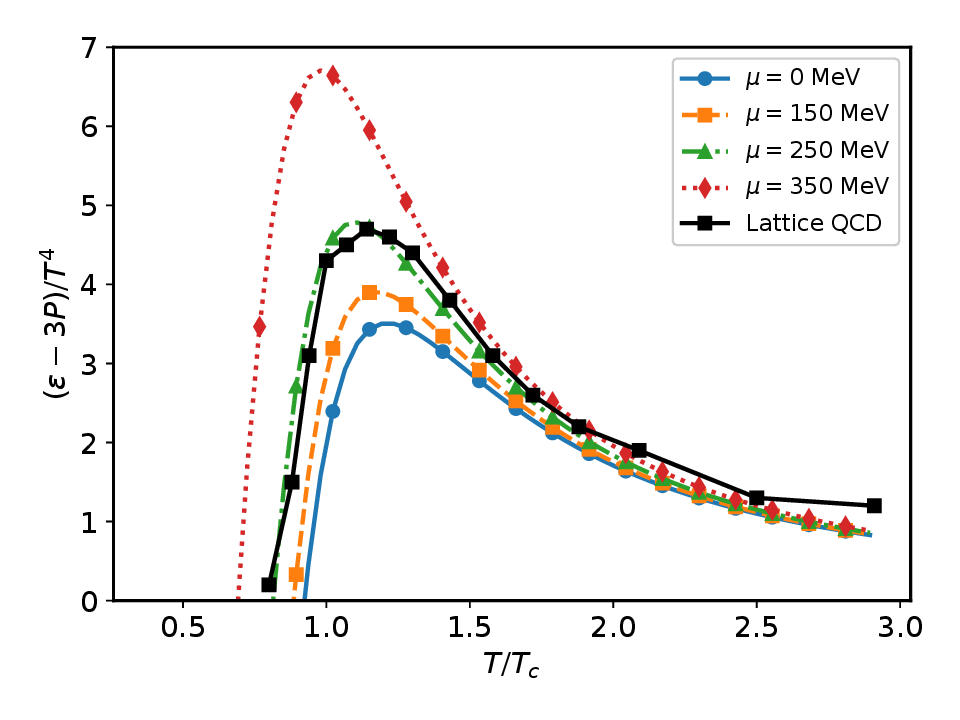}
\caption[]{
Interaction measure vs scaled temperature $T/T_c$ for the various values 
of the quark chemical potential $\mu$. 
}
\label{scaling}
\end{figure}

\par
\begin{figure}[t]
\centering
\includegraphics[width=3.1in]{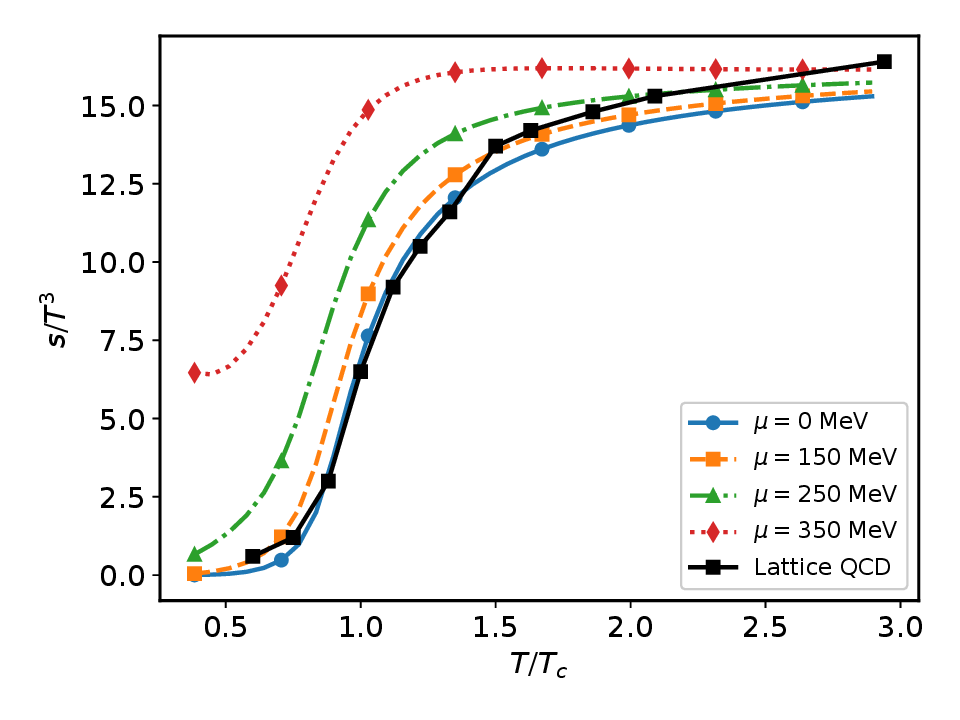}
\caption[]{
Entropy vs temperature $T/T_c$ for the various values of the quark chemical 
potential $\mu$.      
}
\label{scaling}
\end{figure}

\par
\begin{figure}[t]
\centering
\includegraphics[width=3.1in]{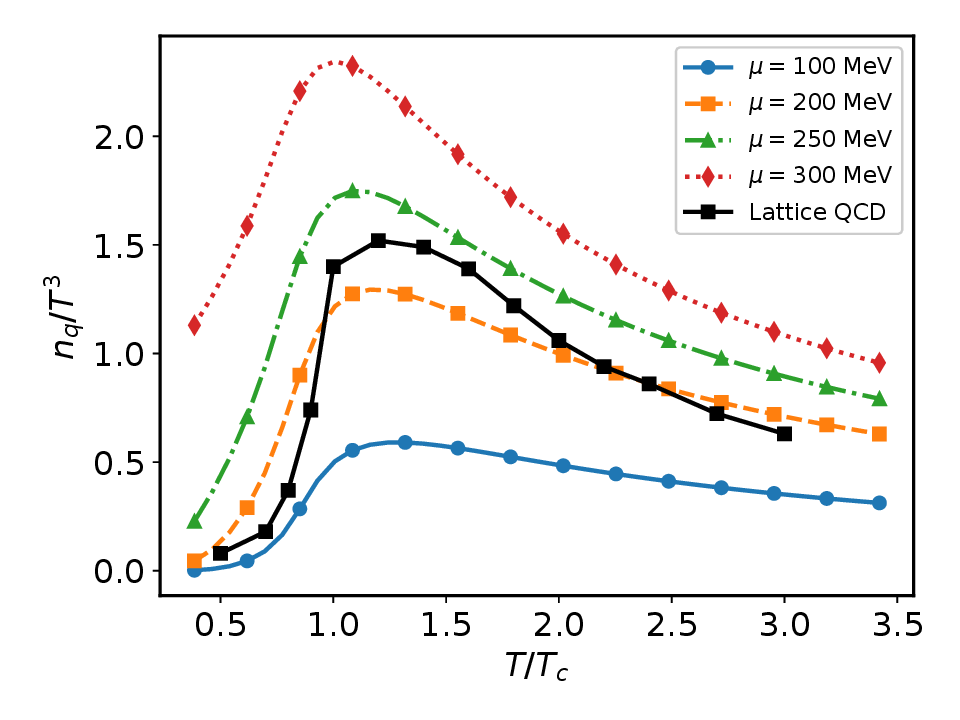}
\caption[]{
Quark number density vs scaled temperature $T/T_c$ for the various values 
of the quark chemical potential $\mu$.      
}
\label{scaling}
\end{figure} 
\par
\begin{figure}[t]
\centering
\includegraphics[width=3.1in]{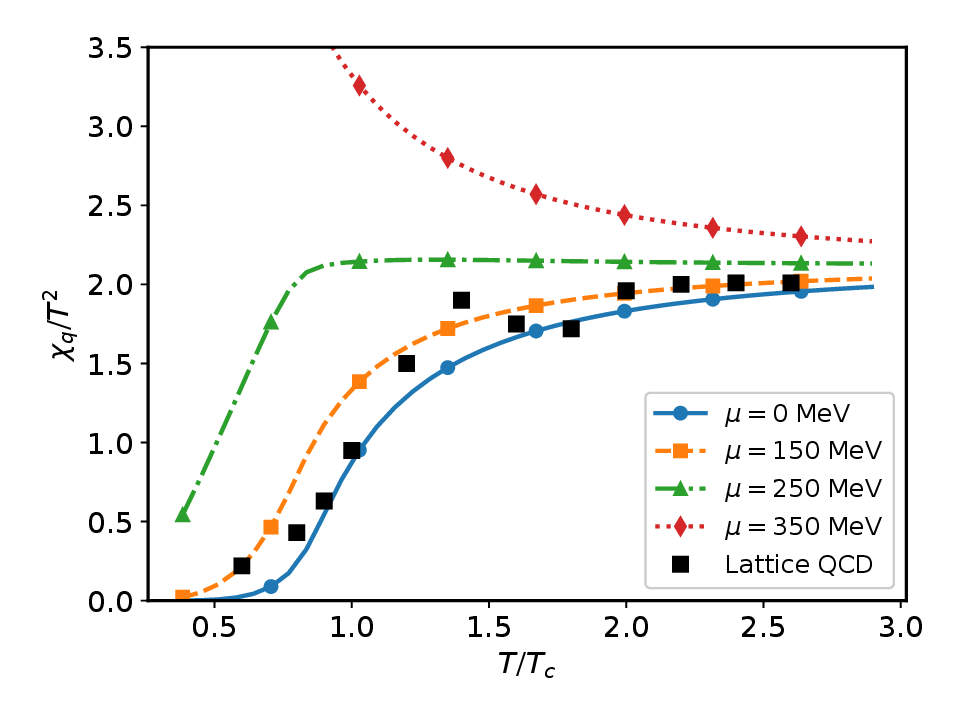}
\caption[]{
Susceptibility vs scaled temperature $T/T_c$ for the various values of the 
quark chemical potential $\mu$.      
}
\label{scaling}
\end{figure}
\par
\begin{figure}[t]
\centering
\includegraphics[width=3.1in]{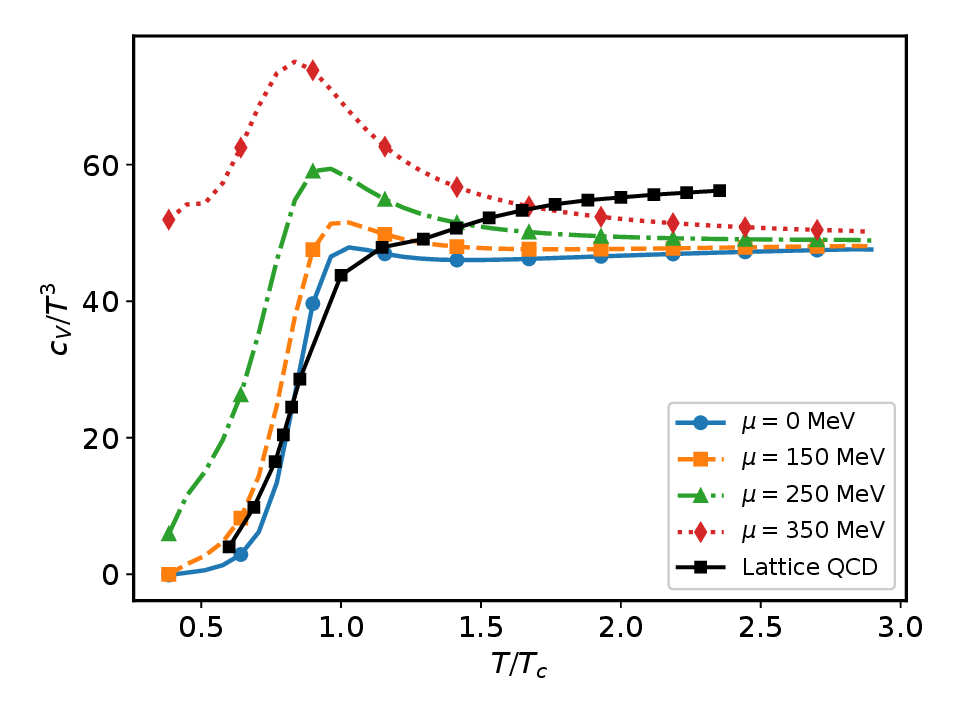}
\caption[]{
Specific heat vs scaled temperature $T/T_c$ for the various values of the quark chemical potential $\mu$.      
}
\label{scaling}
\end{figure}

\section{\bf Result}
\par
We have calculated the relevant quantities from the grand canonical 
potential of the PNJL model using chemical potential in the Polyakov 
loop potential. In the Fig. $1$, it presents a three-dimensional plot 
of the Polyakov loop
$\phi$ as a function of temperature and quark chemical potential. The
result shows that the Polyakov loop $\phi$ undergoes a gradual transition 
from the confined to the deconfined phase at both low and high chemical 
potential values. The loop $\phi=0$ 
to $\phi \rightarrow 1$ shows completely transformations to the deconfined 
phase from the temperature $T=100~MeV$ to $T=400~MeV$. 
Further, the numerical calculations of the relevant quantities of the PNJL 
model of chemical potential dependent Polyakov loop potential are 
shown by the corresponding figures.
In the subsequent figures, we plot quark and anti-quark 
distribution function with momentum,~$p$. Then it proceeds 
Polyakov loop function, pressure, energy density, interaction measurement, 
entropy, specific heat, quark number density and susceptibility with 
respect to scaled temperature $T/T_{c}$ at various chemical potentials $ \mu$. 
From these plots it is analyzed to trace the equation of state of the 
PNJL model accounting the chemical potential dependent Polyakov loop potential.
\par
In Fig.$2$, it is plotted the quark distribution function vs momentum
at three Polyakov loop values say $\phi =0.1,~0.5 ~$ and $1.0$. It means the 
quark distribution function is classified at three regions of Polyakov loop. 
One is said to be confined phase where hadrons dominant the system. 
Second one is considered to be mixed phase where the Polyakov loop 
function $\phi=0.5$. 
The third one is deconfined phase where quarks and gluons are found to 
be free. When the momentum is around $270~MeV$, distribution function 
of quark is higher in confined phase whereas at large value of the momentum 
it is dominated by deconfined phase. The intermediate phase at which mixed 
phase coexist, the quark distribution function is in between the confined 
and deconfined at the lower momentum as well at higher momentum.
\par
In Fig. $3$, the anti quark distribution function is plotted with momentum
at all these three Polyakov loop values. The distribution function has 
a completely different behaviour from quark distribution function.
For the entire range of momentum, deconfined case has the larger anti-quark
distribution with respect to the intermediate and confined phases. It means
the anti-quark has a dominating factor in deconfined phase up to the momentum
$600~MeV$ and beyond this momentum the anti-quark distributions go to zero.
\par
In Fig. $4$, we look at the variation of quark mass with scaled 
temperature $T/T_{c}$ 
at different chemical potentials starting from vanishing value of 
chemical potential to
$\mu=300~MeV$. The quark mass variation suddenly falls with the 
scaled temperature at higher value of chemical potential and goes to chirality.
At zero chemical potential the quark mass goes in a regular way up to a certain
scaled temperature and after this certain scaled temperature, it falls  
faster like the case of higher chemical potential and merges towards 
the chirality. In this figure we plot the graph taking the data of quark 
mass from lattice and found the quark mass having the similar trend with
the plot of quark mass at chemical potential $\mu=200~MeV$. This indicates 
that the larger chemical potential boosts the transition temperature at early
stage in comparison to lower chemical potential.
\par
Further it indicates the behaviour of the equation of state viz
the pressure and other relevant parameters through the grand canonical 
ensemble. The plot of $P/T^4$  vs scaled temperature $T/T_{c}$ is shown 
in Fig. $5$.   
In the figure, the plots are presented at various chemical potentials
starting from $\mu=0$~to $\mu=300~MeV$ and these are compared with
the lattice data~\cite{yoa}. Our result at lower temperature at zero
chemical potential is negligibly increased up-to the $T/T_{c}=1.4$ and
again a slight increased after $T/T_{c}=1.4$ by lattice over the result of 
our model. However after the introduction of chemical potential
,$P/T^4$ is enhanced over the lattice data. Analysing in details
about the results for different chemical potentials, with the increase 
of the chemical potential, the pressure grows at the beginning of scaled 
temperature 
and after the transition temperature, it grows faster up to $3.0~T_{c}$. 
After this temperature, the pressure saturates and merges for higher scaled 
temperature.
The pressure increases with the temperature as expected, but 
the increment is much faster at low temperature and the increment 
in pressure is saturated and stopped beyond the temperature $T= 2.0~T_c$. 
There is an abrupt uniform increment in the pressure below
the temperature $T=1.6~T_c$ for various values of chemical potential. 
The increment is in the same track with the lattice result. 
Then it reaches a constancy in the pressure for a further increase 
of temperature beyond $T=2.0 ~T_c$. At the lower
temperature, the pressure exhibits absolutely similar behavior to the lattice,
and at the higher
temperature it is the same as predicted by the lattice results.
\par
In Fig. $6$, the variation of energy density with scaled temperature,
$T/T_{c}$ is shown and lattice data for energy density is also plotted
in the same figure~$[56]$. Lattice data has a small increment energy density 
over the present result of zero chemical potential after the scaled temperature,
$T/T_{c}=1.4.$ However, inducted chemical potential results in the 
enhancement of energy density and it becomes closer to the result 
of ideal gas.  
The energy density also increases with scaled temperature. There is a clear
visible transition for large chemical potential at $T=T_{c}$. Then the
energy density slightly falls up-to $\epsilon/T^4= 12.5$.  The energy 
densities of other traces at chemical potentials from $\mu=0$ to $\mu=250~MeV$, 
there is a rapid growth of the energy density and saturate after 
the temperature $T=1.75~T_{c}$. This behaviour is fully compatible to 
the result produced by the lattice calculation.
\par
In Fig.~$7$, the variation of the interaction measure~ $(\epsilon-3p)/T^4$ with 
scaled temperature $T/T_c$ for various chemical potentials is represented.  
 In the graph, we also plot the lattice data~$[56]$. For this interaction 
measurement, the result shows almost a similar to the trace
of chemical potential $\mu=250~MeV$ where it aheads the value from the value
of zero chemical potential and $\mu=150~MeV$.
Furthe, we know that interaction measure $(\epsilon-3p)/T^4$ at 
critical temperature, $T_c$ is at slightly changed points for different
chemical potentials. The interaction $(\epsilon-3p)/T^4 $ is large at high 
values of the chemical potential at the transition temperature and falls 
down with the increase of scaled temperature. The pattern is similar for all 
the chemical potentials to vanishing chemical potential. 
However, the magnitude of $(\epsilon-3p)/T^4 $ lies within the range of 
pressure and energy density, only at larger scaled temperature,
the interaction measure falls and constancy is reached for all the chemical 
potentials. Moreover, the behaviour of $(\epsilon-3p)/T^4 $ lies almost
in the region of interaction measurement of the lattice calculation.
\par
Now in Fig. $8$, the variation of entropy density as a function of 
scaled temperature $T/T_{c}$ is plotted in comparison with the 
lattice~$[56]$.
At scaled temperature higher than $T/T_{c}=1.5$, the result produced by lattice
is almost same with the entropy of our model for almost all chemical potential.
However the lattice result of entropy is low at low scaled temperature
below $T/T_{c}=2.8$. It means disorderness of the system is found minimum at
low scaled temperature. This minimum is predicted by the thermodynamic
nature of fluid. However for high chemical potential the entropy is absolutely
large in our model.
 Entropy indicates measurement of the
number of possible micro-states in the phase space of the system. 
The result is slowly traced for scaled temperature less than one, 
$T/T_{c} < 1.0$ for smaller chemical potential whereas the entropy 
density rapidly traces for larger
chemical potentials starting from lower scaled temperature. However, the 
entropy for maximum chemical potential say $\mu=350~MeV$, rises higher and 
constancy is obtained when the scaled temperature is around $1.5$.
The constancy of entropy for all the chemical potentials is to be 
obtained in the range of temperatures $(1.3-2.0)~T_{c}$.    
The result is similarly produced with the expected value of lattice for
entire range of temperature $(0-3.0)~ T_{c}$. 
So, it indicates properties like phase
transition of QGP on the basis of discontinuity of first order 
and it also describes about the equilibrium state and disordered condensate 
states of the system. 
Therefore, the entropy density shows a complete
information about the transition of the system and its disordered states.
\par
Further, we find out the quark number density $n_q$ vs scaled 
temperature $T/T_c$ and it is compared with available lattice data~$[56]$.
The plot is of same order at the low scaled temperature and at high 
scaled temperature, where QGP phase is obtained, has larger quark number
density. It is due to the presence of high amount of chemical potential.
Due to the high chemical potential the number density is increased. 
It is an absolute result with the introduction of chemical potential. It is 
shown in the Fig.~$9$. Here, the quark number density rises with the scaled 
temperature $T/T_c~\rightarrow 1.0$. Then it starts gradually falling with 
the increased of scaled 
temperature. The constancy of quark number density probably obtains at the
high temperature. Up to the temperature $T=3.5~T_{c}$ the number density shows 
a slight variation for the chemical potentials. 
There is a regular increment of the quark number density
at the lower temperature for all chemical potentials and after a certain
value for all the chemical potentials, a gradual falls is found in a 
uniform pattern.
\par
Again, quark susceptibility is evaluated for the 
chemical potentials dependent Polyakov loop potential.  
This is the fact that the intrinsic fluctuations of the system are 
closed to thermal equilibrium measured by number susceptibility. 
So Fig.~$10$, is plotted for presentation of quark susceptibility 
and its comparison with lattice~\cite{CRM}. So Susceptibility is more 
in the case of high chemical potential and it is almost similar at the 
zero chemical potential. Similar pattern is observed in the 
susceptibility with the lattice
at lower chemical potential of $\mu=150~MeV$ of our model. As the chemical
potential increased, then susceptibility increased. It is a true picture
of having abundant charge particles. In addition to it, 
the figure shows a higher value of susceptibility for larger chemical 
potential and decreases with the change of scaled temperature beyond 
the critical temperature.
However, the quark number susceptibility rapidly goes, up to $T=1.3~T_{c}$
for the chemical potentials $\mu=0$ to $\mu=250~MeV$ and saturate after
the temperature $T=2 ~T_{c}$. It traces a similar pattern with the lattice 
and the result shows an enhancement at low temperature 
and match with the expected lattice at high temperature 
reported by other authors. The increment of susceptibility 
is found up to the temperature $T=2.2~T_{c}$ for the change of 
chemical potentials $\mu$ say from $ 0 $ to $250~MeV$.
It implies that the model demonstrates more faithful linear functions and 
constancy in quark number susceptibility with the
increase in temperature beyond $T=2.0~T_{c}$.
\par
Finally, in Fig.$11$, we show variation of the specific heat $C_v$ at constant 
volume. The darker plot is the trace of lattice~\cite{aba}. In the 
specific plot there is a little different of lattice over our value 
of specific heat 
after $T/T_c= 1.5$. Lattice has a small increment over the specific heat of 
our model.
In the low $T/T_{c}$ the specific heat of higher chemical potential
of our model has larger in comparison to lattice and it almost similar
for smaller chemical potential. So the specific heat is found similarity 
with other theoretical calculations for the values of chemical potentials 
beginning from $\mu=0$ to
$\mu=250~MeV$. In these range of chemical potentials the specific heat is fully
similar behaviour with calculations of other models. However, there is a little
shift in the specific heat below the scaled temperature $1.0$. Below it there
is rise of specific heat and after the temperature $T=~T_{c}$ it falls and
approaches the constancy with other chemical potentials.
It shows the transition behaviour of the system at the temperature
$T_{c}=170~MeV$
\par In this way, we can in depth pursue our investigation of thermodynamic 
properties to let us know the QCD behavior accurately. 
So the investigation with the initialization of chemical potential 
in Polyakov loop potential boosts us in determining the phase transition 
to a slightly higher temperature. 
It is summarized that the PNJL model has successfully covered  
both the important properties of the NJL model by synthesizing the QCD phase 
structure of confinement and chiral symmetry breaking
and it also explains the confinement-deconfinement phase transition. 
The model details in QCD phase structure after accounting the consideration 
of the whole interaction among the particles in the system. 
So the Polyakov loop model by using chemical potential dependent
Polyakov loop potential is considered for the investigation of our purpose. 
However, it is understood that the model can recreate
two flavor thermodynamic properties of QCD and it
can explain the 
initial expectation of QCD plasma by taking the 
equation of state as $\epsilon$  
through the Stefan-Boltzmann law. So the model has resolved the difficulty
of the perturbation
theory in recreating the lattice results.
The coupling of quarks to the Polyakov loop produces a statistical repression 
in thermodynamic properties of the one- and two-quark flavor model.
The chiral and deconfinement transition temperature is enhanced if the chemical potential is presented, although the 
deconfinement transition temperature endured a much weaker effect. 
So all bulk thermodynamic parameters can be reproduced as a 
qualitative behavior of temperature and chemical potential. 
A thorough study of the thermodynamic properties of the PNJL model thus 
yields a reasonably accurate picture of QCD. Nevertheless,
this mechanism can also induce a first-order phase transition at 
low chemical potential. The effective QCD model therefore captures many 
features of chiral symmetry breaking \cite{th,tk} and deconfinement through 
the effective potential derived from the pure gauge sector. 
This enables a meaningful description of the formation and  
structure of the QCD phase diagram.

\section*{\bf Acknowledgments:}
We are very grateful to some of our colleagues for their suggestions in 
fulfilling the manuscript's writing and for their untiring efforts in 
advising for the manuscript.
The author, N S Yadav, thanks the University of Delhi, Delhi  
for providing initial financial support at the start of this research 
and CSIR, New Delhi for awarding a junior research fellowship (JRF) 
that enabled the success of this work. We also thank Institute of 
Eminence (IOE),University of Delhi for giving faculty research grant 
Ref. No./IOE/2025-26/12/FRP.

\end{document}